\documentclass{elsart}               

\usepackage[utf8]{inputenc}
\usepackage[T1]{fontenc}

\usepackage{graphicx}          
\usepackage{float}
\usepackage{amsmath,amsfonts,amssymb}

\let\theoremstyle\undefined
\usepackage{amsthm}

\usepackage{natbib}
\usepackage{dsfont} 
\usepackage{algorithm,algcompatible} 

\usepackage{stmaryrd} 

\newcommand{\mv}[1]{\boldsymbol{#1}}
\newcommand{\suma}[2]{\sum_{#1}^{#2}}

\newtheorem{lemma}{Lemma}
\newtheorem{theorem}{Theorem}

\begin{document}

\begin{frontmatter}

\title{On the Time and Energy Optimality Trade-offs\\in Zero Vibration Input Shaping Design Problems}
\thanks{This project was co-funded by the European Union under the project Robotics and Advanced Industrial Production, reg. no. CZ.02.01.01/00/22\_008/0004590. The second author also acknowledges support from the Czech Science Foundation under project No. 25-16357S}


\author[M]{Martin Goubej}\ead{mgoubej@ntis.zcu.cz},    
\author[T]{Tom\'{a}\v{s} Vyhl\'{i}dal}\ead{tomas.vyhlidal@fs.cvut.cz}               

\address[M]{NTIS Research Centre, Faculty of Applied Sciences, University of West Bohemia, Technick\'{a} 8, 306~14 Pilsen, Czechia}  
\address[T]{Department of Instrumentation and Control Engineering, Faculty of Mechanical Engineering, Czech Technical University in Prague, Technick\'{a} 4, 166~07, Prague 6, Czechia.}             


\begin{abstract}                          
This paper addresses the inherent trade-off between time and energy/spectral optimality in the design of zero-vibration input shapers. Building upon frequency-weighted $H_2$ optimal shaping, we show that the shaper length can be systematically exploited as a~tuning parameter rather than being prescribed a priori. New theoretical results establish a strictly decreasing sequence of optimal quadratic costs with increasing shaper length. This property allows the original multi-objective nonlinear design problem to be replaced by a sequence of simpler convex optimisation problems. Based on these results, a compact design procedure is proposed to determine the minimum feasible shaper length and systematically increase it to meet prescribed frequency-domain requirements. Numerical and experimental studies on a benchmark motion control  system demonstrate the resulting time--spectral performance trade-off and show improved performance compared with the conventional cascade of an input shaper and a smoothing filter.

\end{abstract}

\end{frontmatter}

\section{Introduction}
The idea of using time-delay-based input shaping to precompensate oscillatory modes of flexible systems dates back to the pioneering work of Smith \cite{smith1957posicast} and was substantially developed by Singer, Seering and Singhose \cite{singer1990preshaping}. Since then, input shaping has become an established technique in robotics and mechatronics, with extensive research on motion control applications \cite{singhose2010command} and generic shaper design methods \cite{singhose2009command}; see \cite{singh2020recent} for a recent survey.
An important research direction casts multimode shaper design as an optimisation problem, allowing various design specifications to be incorporated systematically. Early formulations include FIR-based shaper design using $\ell_1$-norm constrained quasi-convex optimisation \cite{lim1999input} and multi-stage optimisation addressing zero vibration, rise time, and robustness \cite{robertson2001multi}. Joint optimisation of the shaper delays and gains leads to a nonlinear optimisation problem. With prescribed delays, however, the design can be reduced to linear or quadratic programming \cite{singh1995robust,Broeck2008linear}. Generalised FIR shapers were optimised in \cite{cole2011optimal} and later extended to adaptive shaping \cite{cole2011discrete,cole2013direct}, multimode vibration cancellation with high-frequency attenuation \cite{cole2012class}, and $H_2$-optimal vibration suppression \cite{cole2018time}. Constrained linear least-squares optimisation was applied to robust distributed-delay shaper design in \cite{vyhlidal2015parameterization}. This was extended to multi-objective optimisation balancing robustness and response time in \cite{pilbauer2015distributed}, with the resulting Pareto front explicitly characterising their trade-off. In \cite{SINGH2024}, multimode input shapers based on Bernstein polynomial kernels were designed through a feasibility problem, minimising the response time under structural and performance constraints.


Time optimality represents another important direction in input shaping. The equivalence between minimum-time zero-vibration input shaping and time-optimal control of flexible systems was established using Karush--Kuhn--Tucker optimality conditions in \cite{Lau2003}. Time-optimal commands under limited fuel usage were characterised in \cite{Lau2002}, showing that some symmetry properties are preserved under fuel constraints. More recently, a time-optimal rigid-body shaper was combined with zero-vibration shaping for rest-to-rest crane manoeuvres in \cite{Majeed2025}, while zero-vibration shaping was directly incorporated into time-optimal crane trajectory generation in \cite{Maeda2026}. 

In \cite{goubej2020frequency}, frequency-weighted $H_2$ optimisation was introduced for multimode input shapers with prescribed action time. For fixed impulse times, quadratic programming was used to optimise the shaper gains and shape its spectral properties. The action time itself, however, was not part of the optimisation.
Building upon this framework, the present paper addresses the interplay between time and frequency-domain optimality in zero-vibration input shaping. In particular, the paper pursues two objectives:
\begin{itemize}
\item \emph{Objective 1} -- To reveal and explain the fundamental trade-off between the shaper action time and its frequency-domain properties.
\item \emph{Objective 2} -- To propose a compact shaper design procedure that systematically exploits this trade-off to enforce desired spectral properties while minimising the shaper action time.
\end{itemize}

The paper is structured as follows. Section 2 briefly reviews the fundamentals of input shaping. Section 3 formulates the shaper design problem under consideration. Section 4 presents the main theoretical result, revealing the design trade-offs addressed in Objective 1. Section 5 introduces the proposed design method and demonstrates its performance through a numerical example and an experimental study on a benchmark motion control system, thus addressing Objective 2. 

\section{Preliminaries}
We consider a class of shaping filters with a finite impulse response $h_s$ taking the form of a weighted Dirac pulse series
\begin{equation}\label{eq:shaper_cont}
h_s(t)= \suma{i=1}{n}A_i\delta(t-t_i);~t_i<t_{i+1},
\end{equation}
where $\delta$ denotes the Dirac delta distribution (unit impulse), $A_i$ denotes the impulse amplitudes and $t_i$ defines the time shift of the pulses.
The controlled plant is assumed to contain a finite number of $m$ oscillatory modes.
Without loss of generality, the individual modes' contributions can be described by a set of second-order underdamped subsystems and their corresponding impulse responses
\begin{align}
&P_k(s)=\frac{\omega_k^2}{s^2 + 2\xi_k\omega_k s + \omega_k^2},\label{eq:zv_kthmode}\\
&h_{k}(t)=\frac{\omega_k}{\sqrt{1-\xi_k^2}} e^{-\xi_k\omega_k t} \sin(\omega_{dk} t),\nonumber 
\end{align}
where $\omega_{dk}=\omega_k\sqrt{1-\xi_k^2};~k=1,...,m$.
The overall impulse response of the $k-th$ mode to the shaped input is obtained from convolution of $h_s(t)$ and $h_k(t)$ as:
\begin{equation}
h_{sk}(t)\overset{\Delta}{=}h_s*h_k= \suma{i=1}{n}{A_i h_k(t-t_i)\mathds{1}(t-t_i)},
\end{equation}
where $\mathds{1}(t)$ is the Heaviside step function.

\noindent For $t>t_n$, we obtain:
\begin{equation}
h_{sk}(t)=\frac{\omega_k}{\sqrt{1-\xi_k^2}} e^{-\xi_k\omega_k t} \sqrt{C^2+S^2} \sin(\omega_{dk} t-\psi),
\end{equation}
where
\begin{align}\label{eq:CSpsi}
&C(\omega_k,\xi_k)=\sum \limits_{i=1}^{n} A_i e^{\xi_k \omega_k t_i} \cos(\omega_{dk} t_i),\\
&S(\omega_k,\xi_k)=\sum \limits_{i=1}^{n} A_i e^{\xi_k \omega_k t_i} \sin(\omega_{dk} t_i),~\psi=\text{atan2}(S,C).\nonumber
\end{align}
A normalised worst-case relative amplitude of excited vibrations is commonly introduced as
\begin{equation}
V_k(\omega_k,\xi_k)=e^{-\xi_k\omega_k t_n} \sqrt{C(\omega_k,\xi_k)^2+S(\omega_k,\xi_k)^2}.\label{eq:zvn_ar}
\end{equation}
This quantity is often designated as \emph{shaper sensitivity function} \cite{singer1990preshaping}. Minimum, i.e. zero, level of oscillation for mode $k$ can be achieved if and only if:
\begin{equation}
V_k(\omega_k,\xi_k){=}0~ \text{iff}~ C(\omega_k,\xi_k){=}S(\omega_k,\xi_k){=}0,\label{eq:zvn_cond}
\end{equation}
commonly referred to as \emph{zero vibration condition}. 


The function (\ref{eq:zvn_ar}) can also be evaluated for generic values of its two arguments chosen in the vicinity of the resonance mode parameters
\begin{equation}
V_{k}(\omega,\xi);~\omega\neq \omega_k, \xi\neq \xi_k \label{eq:sensf},
\end{equation}
which directly quantifies the shaper's capability to suppress the oscillatory response in the presence of modelling errors. A common strategy to make the shaper robust to resonance model mismatch is to enforce a flat shape of (\ref{eq:sensf}) by setting
\begin{equation}
\frac{\partial^l V_k(\omega_k)}{\partial \omega_k^l}{=}0,~\frac{\partial^l V_k(\omega_k)}{\partial \xi_k^l}{=}0;~l=1,...,d\label{eq:zvd_cond}
\end{equation}
for the first $d$ derivatives.



\section{Problem formulation}
The starting point is the estimated location of $m$ resonance modes expressed by their natural frequencies and damping factors, defining a parametric model set
\begin{equation}
\mathcal{M}\overset{\Delta}{=}\{\omega_1,\xi_1,\omega_2,\xi_2,...,\omega_m,\xi_m\}.\label{eq:modal_params}
\end{equation}
Since a digital implementation is usually targeted, a~discrete-time version of the shaping filter (\ref{eq:shaper_cont}) can be assumed. By setting $0=t_{1}<t_{2}<...<t_{n}$ and $t_{i+1}-t_{i}=T_s, i=1..n-1$ with $T_s$ being a chosen sampling period, the shaper adopts a structure of a digital finite impulse response (FIR) filter which can be represented by a discrete transfer function in the Z-domain as
\begin{align} \label{eq:ISTFD}
{H}\left(z\right)&\overset{\Delta}{=}\frac{y(z)}{u(z)}=\underset{i=1}{\overset{n}{\sum}}A_{i}z^{-t_i/T_s},
\end{align}
where the integer $N=n-1$ defines the filter order, leading to a corresponding set of shaper amplitudes which may be considered in the form of a vector
\begin{equation}
{\bf h}\overset{\Delta}{=}[A_1, A_2, ..., A_n]^T,
\label{ampl}
\end{equation}
where the entries of $\bf h$ also define the time-sequence of the filter's finite impulse response function $h(k\cdot T_s)=A(k+1);k=0..n-1$. 

The zero-vibration condition (\ref{eq:zvn_cond}) containing the summation terms from (\ref{eq:CSpsi}) can be rewritten by means of a~scalar product
\begin{equation}
\mathbf{c}(\omega_k, \xi_k)\mathbf{h}=0,~\mathbf{s}(\omega_k, \xi_k)\mathbf{h}=0;~k=1..m\label{eq:zv_eq_constr}
\end{equation}
where the elements of the row vectors $\mathbf{c}(\omega_k, \xi_k)\in \mathbb{R}^{1\times n}$ and $\mathbf{s}(\omega_k, \xi_k)\in\mathbb{R}^{1\times n}$ are given as 
\begin{align}   
&c_i\overset{\Delta}{=}{\rm e}^{\xi_k\omega_k t_i}\cos(\omega_k\sqrt{1-\xi_k^2}t_i),\nonumber\\
&s_i\overset{\Delta}{=}{\rm e}^{\xi_k\omega_k t_i}\sin(\omega_k\sqrt{1-\xi_k^2}t_i).
\end{align}

Another standard design constraint comes from the requirement of a~unit DC gain of the shaping filter
\begin{equation}
\mathbf{1}_n \mathbf{h}=1,\label{eq:statgain}
\end{equation}
where $\mathbf{1}_n \in \mathbb{R}^{1\times n}$ denotes an all-ones vector of length $n$.

To enforce robustness against modal-parameter mismatch, the zero vibration derivative condition (\ref{eq:zvd_cond}) for the $l-th$ derivative leads to equality constraints
\begin{align}
&\mathbf{c_d^l}(\omega_k, \xi_k)\mathbf{h}=0,~\mathbf{s_d^l}(\omega_k, \xi_k)\mathbf{h}=0;~k=1..m,\label{eq:zvd_constr2}\\
&\mathbf{c_d^l}(\omega_k, \xi_k)\in \mathbb{R}^{1\times n},~\mathbf{s_d^l}(\omega_k, \xi_k)\in\mathbb{R}^{1\times n},\nonumber \\
&c_{di}^l\overset{\Delta}{=}t_i^l{\rm e}^{\xi_k\omega_k t_i}\cos(\omega_{dk} t_i),~ s_{di}^l\overset{\Delta}{=}t_i^l{\rm e}^{\xi_k\omega_k t_i}\sin(\omega_{dk} t_i).\nonumber
\end{align}

A common practical requirement is to enforce non-negative values of the shaper impulse function $h(k\cdot T_s)\geq 0~\forall k\geq0$, to avoid oscillatory transients in the shaped signal and to prevent unwanted amplification in the filter's frequency response. This can be expressed as an inequality constraint
\begin{equation}
-\mathbf{I}_n \mathbf{h}\leq \mathbf{0},\label{eq:monotono}
\end{equation}
where $\mathbf{I}_n \in \mathbb{R}^{n\times n}$ is the identity matrix.

Consequently, the shaper design procedure can be formulated as a~constrained optimisation problem in the form of 
\begin{equation}
 \min_{\mathbf{h}}\ f(\mathbf{h})~\mathrm{subject\ to }
\left\{
\begin{array}{@{}l@{}}
 \mathbf{A}_{\mathbf{eq}}(\mathcal{M})\mathbf{h}=\mathbf{b}_{\mathbf{eq}}(\mathcal{M}) ,\\
 \mathbf{A}\mathbf{h}\leq\mathbf{b},\end{array}\right.\label{eq:optim}
\end{equation}
where $f(\mathbf{h})$ is an objective function and $\mathbf{A}_{\mathbf{eq}},\mathbf{b}_{\mathbf{eq}},\mathbf{A},\mathbf{b}$ are real matrices of compatible dimensions with entries depending on the modal parameters in (\ref{eq:modal_params}).

\subsection{Time-optimal solution via feasibility problem}
By omitting the objective function $f(\mathbf{h})$ in  (\ref{eq:optim}), the feasibility problem can be solved for a chosen filter length $n$:
\begin{equation}
 Find~any~\mathbf{h}\in \mathbb{R}^{n} s.t.
\left\{
\begin{array}{@{}l@{}}
 \mathbf{A}_{\mathbf{eq}}\mathbf{h}=\mathbf{b}_{\mathbf{eq}} ,\\
 \mathbf{A}\mathbf{h}\leq\mathbf{b}.\end{array}\right.\label{eq:feas}
\end{equation}
Generally speaking, lower values of $n$ are preferred in practice to minimise the shaper action time and the corresponding transient delay it introduces in the shaped signal.  The feasibility check (\ref{eq:feas}) can be performed using state-of-the-art numerical methods for the linear programming (LP) problem. A minimum feasible shaper length $n_{min}$ is introduced as
\begin{equation}
n_{min}\overset{\Delta}{=}\min_{n \in \mathbb{Z}^+} \; n \quad \text{subject to} \quad \exists\, \mathbf{h} \in \mathbb{R}^n : \; \text{constraints}(\mathbf{h}).\label{eq:nmin}
\end{equation}
Problem (\ref{eq:nmin}) can be solved, for example, by a bisection algorithm
outlined in \cite{Broeck2008linear}.

\subsection{Quadratic optimal shaper-smoother}

Once the minimum feasible filter length $n_{min}$ was found, the objective function $f(\mathbf{h})$ in (\ref{eq:optim}) can be chosen as
\begin{equation}
    f(\mathbf{h})=\mathbf{h^T h}=\underset{\forall i}{\sum}{A_i}^2=\frac{T_s}{2\pi}\int_{-\pi/T_s}^{\pi/Ts}| H(e^{j\omega T_s})| ^2\mathrm{d}\omega,\label{eq:quadfunc}
\end{equation}
where $\mv{h}\in\mathbb{R}^{n\geq n_{min}}$ and $f(\textbf{h})=||H(z)||^2_2$ is the squared $H_2$ system norm of the shaper. This particular choice leads to important practical advantages: a favourable reduction in the average shaping filter gain and smoothing of the produced outputs, which are easier to track by physical actuators; see the discussion in \cite{goubej2020frequency}.


The cost function in (\ref{eq:quadfunc}) together with the linear constraints in (\ref{eq:optim}) constitute a convex \emph{quadratic programming problem} (QP) for which a global optimal solution can be found using existing numerical solvers. Filters with dimensions of $n\sim 10^3$ can be found efficiently in a~matter of seconds by means of a standard desktop PC.

\section{Time vs energy and frequency-domain optimality in shaper design problems}

Next, we prove the existence and properties of the quadratic-optimal shaper-smoother obtained for $n>n_{min}$, establishing a connection between the shaper length and its corresponding $H_2$ system norm. Lemma 1 establishes the existence of shaping filters with monotonically decreasing $H_2$ gain as the allowed shaper dimension increases. Lemma 2 shows there is a non-empty feasible set under the formulated design constraints. Based on these results, Theorem 1 proves the existence of optimal solutions that yield shaping filters with decreasing $H_2$ norm. Lemma 3 and Theorem 2 complement these results in a more general case of frequency-dependent scaling and a weighted $H_2$ criterion.
\vspace{0.2cm}

\begin{lemma}
    Assume a set of three real-valued vectors
    \begin{align}
        &\mathbf{h_1}\in\mathbb{R}^{n_1 \times 1}, \mathbf{h_2}\overset{\Delta}{=}\left[\frac{1}{2},\frac{1}{2}\right]^T, \mathbf{h_3}\overset{\Delta}{=}\mathbf{h_1}*\mathbf{h_2},
        \label{eq:h123}
    \end{align}
    where  $\mathbf{h_3}\in\mathbb{R}^{(n_1+1) \times 1}$ is constructed using the convolution operator $*$ as follows
    \begin{equation}
\mathbf{h_3}[k]= \sum_{j} \mathbf{h_1}[j]\, \mathbf{h_2}[k-j+1], \quad k = 1, \dots, n_1+1.
    \end{equation}
    The following scalar product inequality holds
    \begin{equation}
        \mathbf{h_1^T h_1}>\mathbf{h_3^T h_3};~\forall n_1\geq 1,~\mathbf{h_1}\neq 0.\label{eq:ineq_energy}
    \end{equation}
\end{lemma}


\vspace{-0.8cm}
\begin{proof}
    The scalar case for $n_1=1$ is straightforward, since $\mathbf{h_3^Th_3}{=}\frac{1}{2}h_1^2<h_1^2$. For $n_1>1$, assume a $\mathbb{R}^{(n_1+1)\times n_1}$ Toeplitz matrix expressing the convolution operator as
    \begin{equation}
        \mathbf{h_3}=\mathbf{H_2}\mathbf{h_1},~\mathbf{H_2}\overset{\Delta}{=}
\begin{bmatrix}
a      & 0      & 0      & \cdots & 0      \\
a      & a      & 0      & \cdots & 0      \\
0      & a      & a      & \cdots & 0      \\
\vdots & \ddots & \ddots & \ddots & \vdots \\
0      & \cdots & 0      & a      & a
\end{bmatrix};~a=\frac{1}{2}.\label{eq:matrix_conv}
    \end{equation}
The inequality (\ref{eq:ineq_energy}) can be rewritten by means of (\ref{eq:matrix_conv}) as
\begin{equation}
    \mathbf{{h}_1^T}\left(\mathbf{I-H_2^TH_2} \right)\mathbf{{h}_1}>0~\forall \mathbf{{h}_1}\neq 0.\label{eq:quadform}
\end{equation}
The real symmetric $\mathbb{R}^{n_1\times n_1}$ matrix $\mathbf{H_2^TH_2}$ has a tridiagonal form of
\begin{equation}
    \mathbf{H_2^TH_2}=\begin{bmatrix}
a & b & 0 & \cdots & 0 & 0 \\
b & a & b & \cdots & 0 & 0 \\
0 & b & a & \cdots & 0 & 0 \\
\vdots & \ddots & \ddots & \ddots & \vdots & \vdots \\
0 & 0 & 0 & \cdots & a & b \\
0 & 0 & 0 & \cdots & b & a
\end{bmatrix};~a=\frac{1}{2},~b=\frac{1}{4},
\end{equation}
with the set of eigenvalues expressed in the explicit form 
\begin{equation}
    \lambda_k=a+2b\cos\left(\frac{\pi k}{n_1+1}\right);~k=1,...,n_1.\label{eq:spektrum_H2}
\end{equation}
Since $\lambda_k\in (0,1)~\forall k,~\forall n_1$, also the eigenvalues $(1-\lambda_k)$ of the matrix $\mathbf{I-H_2^TH_2}$ span the same interval, making the quadratic form in (\ref{eq:quadform}) positive definite, which completes the proof.
\end{proof}

\begin{lemma}
Assume the vector $\mathbf{h_1}$ from (\ref{eq:h123}) belongs to the feasible space subject to the constraints in the optimisation problem (\ref{eq:feas}). Then, also the vector $\mathbf{h_3}$ belongs to the feasible space corresponding to the same design problem with the increased dimension of $n_1+1$.
\end{lemma}
\vspace{-0.4cm}
\begin{proof}
    From the definition of the convolution operator in (\ref{eq:h123}), we may write
    \begin{equation}
        \mathbf{h_3}=\frac{1}{2}[\mathbf{h_1^T},0]^T+\frac{1}{2}[0,\mathbf{h_1^T}]^T,
    \end{equation}
    from which the fulfilment of the equality and inequality constraints defined by \eqref{eq:statgain} and \eqref{eq:monotono} follows directly. Next, consider a vector
    \begin{equation}
        \mathbf{c_3}\overset{\Delta}{=}[c_{1:n_1+1}],
    \end{equation}
    where the subscript $1:n_1+1$ denotes the range of indices $i$ used to fill the $\mathbb{R}^{(n_1+1)\times 1}$ vector using the function $c_i$ from (\ref{eq:zv_eq_constr}). The scalar product
    \begin{equation}
        \mathbf{c_3h_3}=\frac{1}{2}\left(\underbrace{[c_{1:n_1}]\mathbf{h_1}}_{=0}+\underbrace{[c_{2:n_1+1}]\mathbf{h_1}}_{=0} \right)=0,
    \end{equation}
    where the vanishing of the first term comes directly from the initial assumptions on $\mathbf{h_1}$ and the second term equals zero because
    \begin{equation}
        [c_{2:n_1+1}]=e^{\xi_k\omega_kT_s}(\cos(\omega_{dk} T_s)[c_{1:n_1}]-\sin(\omega_{dk} T_s)[s_{1:n_1}]),
    \end{equation}
    and the multiplication by $\mv{h_1}$ nullifies both terms due to the zero scalar product condition (\ref{eq:zv_eq_constr}). This validates the first equality constraint in (\ref{eq:zv_eq_constr}) of the respective shaper design problem (\ref{eq:optim}). The remaining equalities involving the vector $\mathbf{s}$  and the derivatives conditions for $\mathbf{c_d,s_d}$ can be proven following the same steps.
    The inequality constraint (\ref{eq:monotono}) is fulfilled by the vector $\mv{h_3}$ due to the properties of the discrete convolution in (\ref{eq:h123}),  preserving the non-negativity of the entries of $\mv{h_1,h_2}$ in the resulting transform.
\end{proof}

\begin{theorem}
If there is a non-empty feasible set for the shaper design problem in (\ref{eq:feas}) of any dimension $n_1$, increasing the dimension to $n>n_1$ preserves the feasibility of the problem. The unique solution of the quadratic-optimal shaper minimising the cost (\ref{eq:quadfunc}) guarantees a~monotonic decrease of the shaper's H2 norm with the increasing shaper length $n$.
\end{theorem}
\vspace{-0.3cm}
\begin{proof}
    The first statement regarding the problem's feasibility follows directly from Lemma 2, which shows that there always exists a non-trivial solution in a~higher-dimensional space that preserves all formulated design constraints. The second statement regarding the decrease in the quadratic norm is a direct consequence of Lemma 1. Extension to higher dimensions for $n>n_1+1$ is possible by induction; one may construct a vector $\mathbf{\bar{h}_2}$ of any length $n_2>2$ by a repeated convolution $\mathbf{\mathbf{\bar{h}_2}=h_2*(h_2*(h_2...))}$ using the $\mv{h_2}$ from Lemma 1, and the proven properties will still hold. Alternatively, one may use any vector $\mathbf{h_2}$ with non-negative entries fulfilling the spectrum condition for the associated convolution matrix $\sigma(\mathbf{{H_2}^T{H_2}})\in(0,1)$, giving a set of sufficient conditions as a~side result of Lemma 2. The uniqueness of the quadratic-optimal filter stems from the properties of the underlying QP problem (\ref{eq:optim}) whose solution can be approached directly using numerical optimisation.
\end{proof}
\vspace{-0.2cm}
Next, we generalise the result for an arbitrary frequency-dependent weighting  proposed in \cite{goubej2020frequency}. The main idea is to introduce a weighting filter $W$ connected serially to the input shaper to be designed, forming a modified system
\begin{equation}
F(z)=H(z)W(z).\label{eq:vaha1}
\end{equation}
The overall impulse function of the serial connection (\ref{eq:vaha1}) is given by the convolution operator
\begin{align}
h_F(k)&=\mathcal{Z}^{-1}\{F(z)\}=(h*h_W)(k),\nonumber\\
h_W(k)&=\mathcal{Z}^{-1}\{W(z)\},~dim(\mathbf{h_W})\overset{\Delta}{=}w\label{eq:vaha2}.
\end{align}
The quadratic cost function $f(h)$ in (\ref{eq:quadfunc}) is then replaced by its weighted version as follows
\begin{equation}
f_W=||H(z)W(z)||_2^2=\mathbf{h_F}^T{\bf h_F}=(h*h_W)^T(h*h_W).\label{eq:quadprog4}
\end{equation}
The discrete convolution which forms the vector $\mathbf{h_F}$ in (\ref{eq:quadprog4}) can be expressed as a matrix product
\begin{equation}
\mathbf{h_F}=\mathbf{Wh},\label{eq:quadprog5}
\end{equation}
where $\mathbf{W}\in\mathbb{R}^{f\times n};~f=w+n-1$ is a corresponding Toeplitz convolution matrix containing the impulse function of the weighting filter $W(z)$
\scriptsize
\begin{equation}\label{convmat}
\mathbf{W}\overset{\Delta}{=}\left[\begin{array}{ccccc} h_W(0) & \hdots & 0 & 0 &0 \\ h_W(1) & h_W(0) & \hdots & 0 &0 \\ h_W(2) & h_W(1) & h_W(0) & \hdots &0 \\ \vdots & \vdots & \vdots & \ddots & \vdots \\ 0&\hdots&h_W(w-1)&h_W(w-2)&h_W(w-3)\\ 0&0&\hdots&h_W(w-1)&h_W(w-2)\\0&0&0&\hdots&h_W(w-1) \end{array} \right].
\end{equation}
\normalsize
Substitution of (\ref{eq:quadprog5}) to (\ref{eq:quadprog4}) leads to the quadratic cost
\begin{equation}
f_W=\mathbf{h_F}^T\mathbf{h_F}=\mathbf{h}^T\mathbf{W}^T\mathbf{W}\mathbf{h}\overset{\Delta}{=}\mathbf{h}^T\mathbf{Q}\mathbf{h}\label{eq:quadprog6},
\end{equation}
with the corresponding frequency-domain interpretation
\begin{equation}
||F(z)||_2^2=\frac{T_s}{2\pi}\overset{{\pi/Ts}}{\underset{-\pi/T_s}{\int}}|H(e^{j\omega T_s})W(e^{j\omega T_s})|^2\mathrm{d}\omega.\label{eq:quadprog7}
\end{equation}
Comparison of (\ref{eq:quadprog7}) with (\ref{eq:quadfunc}) reveals the additional frequency-dependent scaling introduced by the weighting operator. The added degree of freedom can be used to enforce specific spectral properties of the shaping filter to achieve desirable smoothing and robustness properties, see \cite{goubej2020frequency} for a detailed discussion.

\vspace{0.2cm}
\begin{lemma}

Assume the three real-valued vectors $\mv{h_1,h_2,h_3}$ defined in Lemma 1 and the corresponding vectors $\mv{h_{F1}}\overset{\Delta}{=}\mv{h_1*h_W=W_1h_1}$ and $\mv{h_{F3}}\overset{\Delta}{=}\mv{h_3*h_W=W_3h_3}$ obtained from the convolution with the weighting filter impulse function $\mv{h_w}$ from (\ref{eq:vaha2}) and the associated weighting matrices $\mv{W_{1}}\in\mathbb{R}^{n_1+w-1\times n_1},\mv{W_{3}}\in\mathbb{R}^{n_1+w\times n_1+1}$ constructed from (\ref{convmat}). The following weighted scalar product inequality holds
    \begin{align}
        \mathbf{h_1^T W^T_1W_1h_1}>\mathbf{h_3^T W^T_3W_3h_3};\nonumber\\
        \forall n_1\geq 1,~\mathbf{h_1}\neq 0,~\mathbf{h_W}\neq 0.
        \label{eq:ineq_energy_w}
    \end{align}
\end{lemma}

\vspace{-0.5cm}
\begin{proof}
Due to the associativity and commutativity of the convolution operator (\ref{eq:h123}), we may write
\begin{align}
\mv{h_{F3}}&=(\mv{h_1}*\mv{h_2})*\mv{h_w}=(\mv{h_2}*\mv{h_1})*\mv{h_w}=\nonumber\\
&=\mv{h_2}*(\mv{h_1}*\mv{h_w})=\mv{\bar{H}_2W_1h_1=\bar{H}_2h_{F1}},\label{eq:weighted_conv}
\end{align}
where $\mv{\bar{H_2}}$ is a convolution matrix with the same structure as $\mv{H_2}$ in (\ref{eq:matrix_conv}) but increased dimensions $(n_1+w)\times(n_1+w-1)$ due to the introduced weighting operator. Now we transform the inequality (\ref{eq:ineq_energy}) using (\ref{eq:weighted_conv}) into 
\begin{equation}
        \mathbf{h_{F1}^T h_{F1}}>\mathbf{h_{F3}^T h_{F3}}=\mathbf{h_{F1}^T \bar{H}_2^T\bar{H}_2h_{F1}}.
        \label{eq:ineq_energy2}
    \end{equation}
\end{proof}
\vspace{-0.5cm}
The spectrum of the matrix $\mv{\bar{H_2^T}\bar{H_2}}$ adopts the same structure as for the case of $\mv{H_2^TH_2}$ in Lemma 1, with the eigenvalues spanning the same interval as in (\ref{eq:spektrum_H2}). Therefore, the quadratic inequality (\ref{eq:ineq_energy}) also holds for the case of the weighted scalar product (\ref{eq:ineq_energy_w}) for an arbitrary weighting filter $W$ and its impulse function $h_w$.

%
\vspace{0.2cm}
\begin{theorem}
The unique solution of the quadratic-optimal shaper minimising the cost (\ref{eq:quadprog6}) guarantees a monotonic decrease of the shaper's weighted H2 norm with the increasing shaper length $n$. For a fixed length $n$, the feasible set is independent of the weighting filter $W$.

\end{theorem}

\vspace{-0.5cm}
\begin{proof}
    The monotonic decrease of the weighted quadratic cost with the increasing shaper length comes directly from Lemma 3. The choice of the weighting operator $W$ affects only the cost function $f(\mv{h})$ in the underlying QP problem (\ref{eq:optim}), but does not change the (in)equality constraints. Therefore, the problem's feasibility space remains the same, and only the cost function values change within this space, shifting the location of the unique global minimum. A sufficient condition for the existence of the global minimum is the positive-definiteness of the weighting matrix $\mv{Q=W^TW}$ in (\ref{eq:quadprog6}). This property is guaranteed due to the structure of the convolution Toeplitz matrix $\mv{W}$ in (\ref{convmat}), which has a full-column rank for any non-zero $\mv{h_W}$.
\end{proof}

\vspace{-0.5cm}
The preceding theorems show an important link between the shaping filter length and the energy of its impulse response, which may be achieved under the formulated design constraints. This constitutes a fundamental design trade-off between the shaper's action time and the achievable spectral properties, expressed through the filter's (weighted) $H_2$ gain. Under Theorem 2, the cost $f_W(n)$ strictly decreases with $n$, whereas the shaper action time $T_h=(n-1)T_s$ strictly increases; hence the feasible optimal points form a discrete Pareto front.


\begin{figure}[t]
\centering
\includegraphics[width=0.48\textwidth]{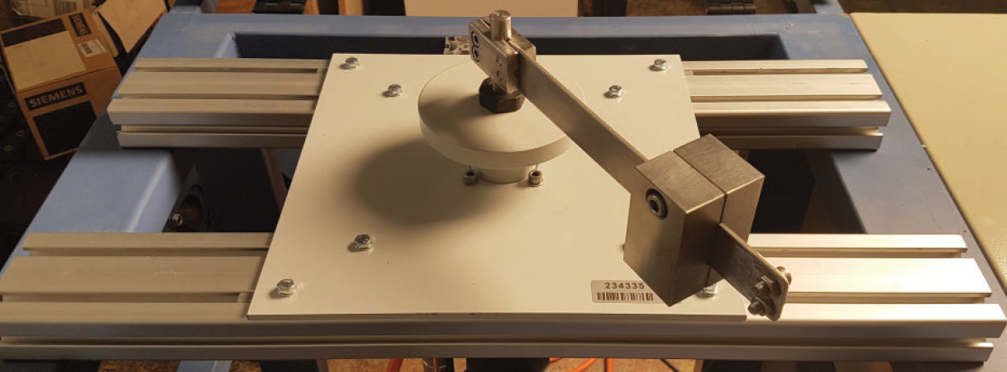}\\
\includegraphics[width=0.48\textwidth]{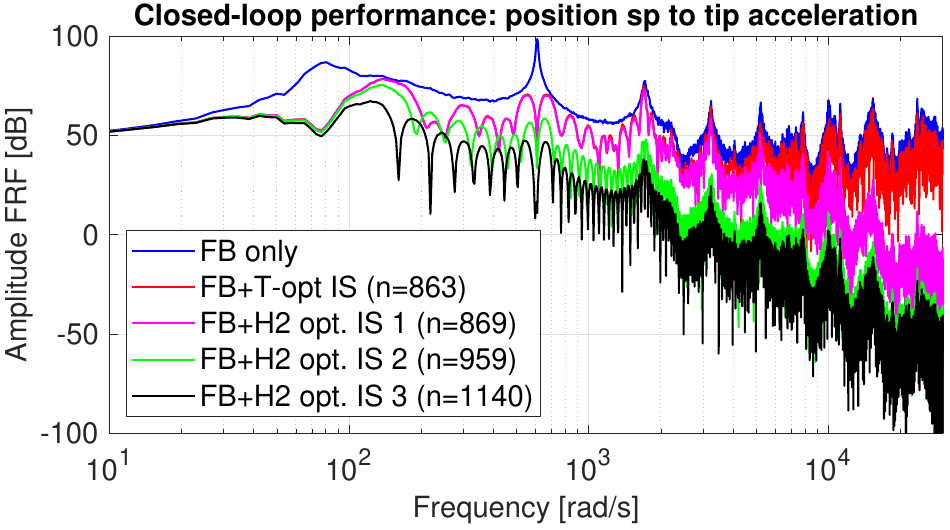}
\caption{Flexible arm manipulator (top) taken as a benchmark problem from \cite{goubej2020frequency}, measured level of excited tip oscillations (bottom) using feedback control only (blue) and with different shaping filter structures applied}
\label{fig_pravitko}
\end{figure}

\section{Numerical and experimental validation}

\begin{figure}[t]
\centering
\includegraphics[width=0.48\textwidth]{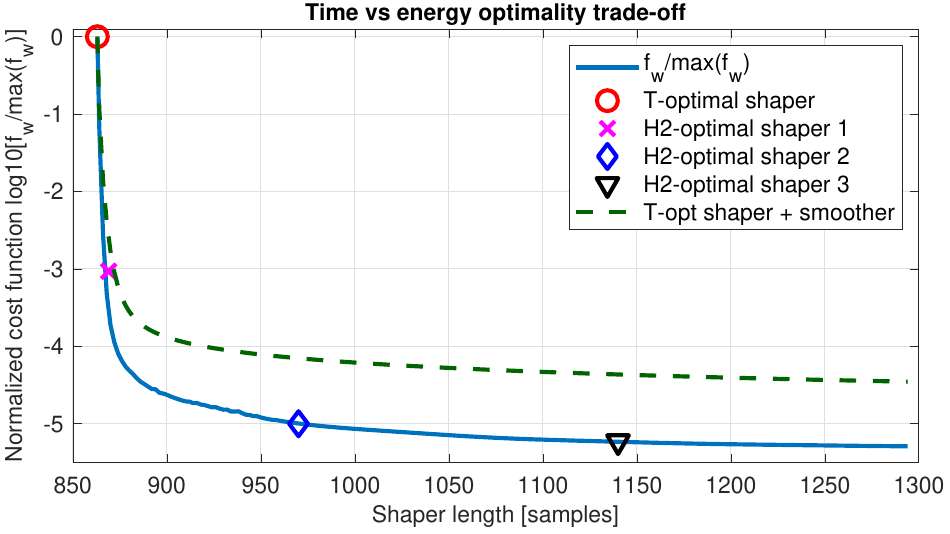}
\caption{Time vs energy optimality trade-off - Pareto front constituted by (weighted) H2 norm for varying filter length, comparison with separate shaper plus smoother design}
\label{fig_tradeoff}
\end{figure}
To demonstrate the utilisation of the established time vs energy trade-off, we revisit and extend the shaper design problem introduced in the prior work \cite{goubej2020frequency}. The goal was to design a robust dual-mode input shaper used to generate position commands in the motion control system of a~flexible robotic arm (Fig. \ref{fig_pravitko}). 
The plant dynamics exhibits two dominant flexible modes with the modal parameters identified experimentally as 
\begin{equation}
\mathcal{M}\overset{\Delta}{=}\{\omega_1,\xi_1,\omega_2,\xi_2\}=\{77, 0.09, 609, 0.004\}.\label{eq:modal_params_example}
\end{equation}
The smoothing functionality of the shaping filter is required to prevent excitation of higher bending modes of the flexible arm, occurring at frequencies over 1900 rad/s (Fig. \ref{fig_pravitko}). Blackman--Hariss window function was chosen to form a high-pass filter to penalise high-frequency gain of the shaper in this region
\begin{align}
h_W(k)=&\{2.1e^{-5},-0.0076,0.076,-0.24,\nonumber\\
&0.35,-0.24,0.076,-0.0076,2.1e^{-5}\}.\label{hw}
\end{align}
The first derivative robustness condition was enforced by setting $l=1$ in (\ref{eq:zvd_constr2}) to achieve the insensitivity to modelling errors, together with the filter monotonicity and unit DC gain constraints from \eqref{eq:statgain} and \eqref{eq:monotono}. The sampling time of the filter was chosen to be $T_s=0.1ms$ as in \cite{goubej2020frequency}.
In this previous study, the shaper length was intentionally fixed to $n=923$ to match the length of the baseline solution using a conventional ZVD-type filter. On the contrary, we revisit this choice here by making the shaper length a free design variable to explore the trade-offs revealed in the theoretical section.
Fig. \ref{fig_tradeoff}. shows the evaluated relative weighted quadratic cost $f_W(n)/f_W(n_{min})$ from (\ref{eq:quadprog6}) as a function of the shaper length $n$, plotted in a logarithmic scale to improve the readability. The red circle marks the time-optimal shaper (\ref{eq:nmin}) with the minimum feasible length of $n_{min}=863$ taps achievable for this particular design problem. Increasing the overall shaper action time clearly leads to the monotonic reduction of the quadratic cost, as proven by the provided Theorems. The points in the plot form a Pareto front for the underlying problem, where any change in the parameters leads to a deterioration in at least one criterion (time vs energy/spectral optimality). The user can choose a~suitable trade-off based on specific application requirements. 
The magenta cross and blue diamond markers in the figure indicate a practically relevant range $n\in[869,959]$ to be assumed in this particular scenario. Shorter filters for $n<869$ yield high cost function values, signalling relatively high H2 gain and insufficient high-frequency roll-off, as emphasised by the introduced weighting filter $h_w$. On the other hand, further improvement of the desired spectral properties comes at the cost of a substantial increase in the shaper action time for $n>959$.

\begin{figure}[t]
\centering
\includegraphics[width=0.48\textwidth]{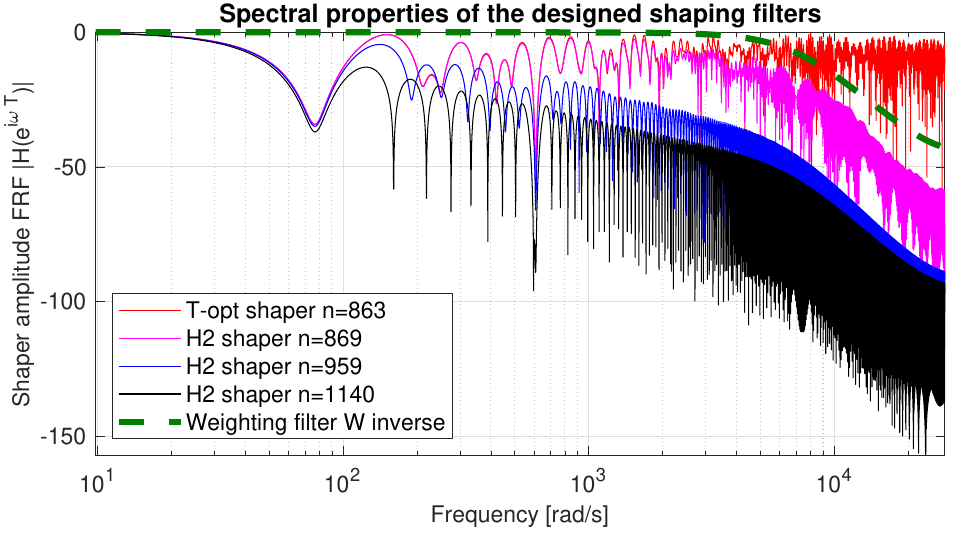}
\caption{Spectral properties of the designed shaping filters - amplitude frequency response function $|H(e^{j\omega T_s})|$ for varying shaper length $n$}
\label{fig_frf}
\end{figure}

The insight gained from the evolution of the cost function $f_W(n)$ is confirmed by examining the corresponding shaper amplitude frequency response functions (Fig. \ref{fig_frf}). The red plot corresponds to the shortest time-optimal solution. The amplitude response has a band-stop shape, with clearly distinct regions around the first two modelled plant resonances at $77,609$ rad/s, and a flat high-frequency region that could excite higher unmodelled bending modes. The high-frequency roll-off cannot be enforced in this case due to insufficient degrees of freedom (shaper complexity), thereby shrinking the feasible space of the underlying optimisation problem considerably. However, significant improvement is achieved for $n=869$. Prolonging the shaper length by only $0.7\%$ allows reaching the desired low-pass characteristics, as prescribed by the green dashed plot (FRF of the weighting filter inverse $1/|W(e^{j\omega T_s})|$). Increasing the shaper length additionally to $n=959$ samples achieves a further decent reduction of the high-frequency gain by approximately -40dB in the critical region. Nevertheless, an extra increase to $n=1140$ ($19\%$ relative to the previous case) does not bring much improvement, as predicted by the cost function values. Fig. \ref{fig_pravitko} shows the experimentally measured amplitude-frequency response function from the position reference setpoint to the tip acceleration, confirming the findings from Fig. 3. Improved high-frequency roll-off and better attenuation of higher bending modes when using longer shaping filters is revealed.

The green dashed line in Fig. \ref{fig_tradeoff}. shows the evolution of the cost function $f_W(n)$ when complementing the minimum-length shaper with a smoothing filter $\mv{h_2}$ used in the Lemmas 1 and 3. While the shaper+smoother structure still achieves monotonic cost reduction, the resulting values are approximately 10x larger, yielding suboptimal results. This supports the proposed integrated optimisation procedure, which handles both vibration reduction and the filter's important spectral properties, rather than combining separate shaper and smoother designs.


\section{Balanced time-frequency input shaper design}
The proposed design procedure is summarised in Algorithm 1 below, which automates the search for an optimal shaping filter while addressing both the modal damping functionality and additional frequency-domain requirements. 
\begin{algorithm}[h]\label{alg}
\caption{Multimode bicriterial robust and optimal shaper-smoother design: }
\begin{algorithmic}[1]
    \REQUIRE Modal parameters $\mathcal{M}$ (\ref{eq:modal_params}), weighting filter impulse function $h_w$ (\ref{eq:vaha2}), spectral threshold $\gamma$ 
    \ENSURE Impulse function of the digital FIR filter $\mathbf{h}$ (\ref{eq:ISTFD})
    \STATE Construct equality and inequality constraints for all the plant oscillatory modes \eqref{eq:zv_eq_constr},\eqref{eq:statgain},\eqref{eq:zvd_constr2},\eqref{eq:monotono}
    \STATE Find the time-optimal solution $n_{min}$ (\ref{eq:nmin}) by means of the feasibility problem (\ref{eq:feas}) using a LP solver
    \STATE Evaluate the weighted quadratic cost $f_W(n)$ (\ref{eq:quadprog6}) by solving the QP problem (\ref{eq:optim}) revealing a suitable range $n\in\{n_{min},...,n_{max}\}$ for the given design problem
    \STATE Select a final shaping filter length $n$ with desirable spectral properties, e.g. as $n^*=min(n\geq n_{min}):||H(z)W(z)||_\infty<\gamma$
    \STATE Revisit modal and spectral requirements in $\mathcal{M},h_w$ if no suitable solution was found
\end{algorithmic}
\end{algorithm}

\vspace{-0.5cm}
First, the design constraints are synthesised from the plant model and provided frequency-domain specifications. A feasibility check is performed to find the time-optimal solution with the minimum shaper length $n_{min}$. Next, a series of quadratic programming problems is solved for the increased filter lengths $n>n_{min}$. The upper bound $n_{max}$ can be set from a stopping rule $\frac{f_W(n-1)-f_W(n)}{f_W(n-1)}<\epsilon$. The user can select the final filter length $n\in<n_{min},n_{max}>$ based on their preference for either shaper duration or its frequency-domain properties. The shape of the cost function $f_W$ provides both qualitative and quantitative guidance on the required filter length to achieve a suitable trade-off.  By checking the inequality $||H(z)W(z)||_\infty<\gamma$, one may find the shortest possible filter with the magnitude response limited by the inverse of the weighting filter $|H(e^{j\omega T_s})|<\gamma|W(e^{j\omega T_s})|^{-1}\forall \omega$, as suggested in step 4.


\section{Conclusion}

We show an inherent trade-off between time and energy/spectral optimality in a generic class of input-shaping filter design problems. 
The shaper length $n$ can be systematically used as a tuning parameter to achieve the design goals, rather than being deliberately or randomly prefixed, as proposed in previous research studies. The new theoretical results establish consistent, monotonic convergence in this process, allowing us to simplify the originally multi-objective, nonlinear problem into a series of simpler convex optimisation tasks that can be solved using existing numerical methods.  
The optimal design with the embedded frequency-domain requirements yields better results than a~conventional approach of combining a shaping filter and a~smoother, as shown in the experimental results.





\bibliographystyle{abbrv}
\bibliography{main}           

@Article{smith1957posicast,
  Title                    = {Posicast control of damped oscillatory systems},
  Author                   = {Smith, Otto JM},
  Journal                  = {Proceedings of the IRE},
  Year                     = {1957},
  Number                   = {9},
  Pages                    = {1249--1255},
  Volume                   = {45},

  Doi                      = {10.1109/JRPROC.1957.278530},
  Publisher                = {IEEE}
}

@article{SINGH2024,
title = {{Distributed-delay input shaper with Bernstein polynomial kernel function}},
journal = {Automatica},
volume = {166},
pages = {111720},
year = {2024},
issn = {0005-1098},
doi = {https://doi.org/10.1016/j.automatica.2024.111720},
author = {Tarunraj Singh and Jaroslav Bušek and Tomáš Vyhlídal},

}

@article{goubej2020frequency,
  title={{Frequency weighted H2 optimization of multi-mode input shaper}},
  author={Goubej, Martin and Vyhl{\'\i}dal, Tom{\'a}{\v{s}} and Schlegel, Milo{\v{s}}},
  journal={Automatica},
  volume={121},
  pages={109202},
  year={2020},
  publisher={Elsevier}
}

@article{singh2020recent,
  title={Recent results in reference prefiltering for precision motion control},
  author={Singh, Tarunraj and Vyhl{\'\i}dal, Tom{\'a}{\v{s}}},
  journal={IFAC-PapersOnLine},
  volume={53},
  number={2},
  pages={8656--8667},
  year={2020},
  publisher={Elsevier}
}

@Article{cole2012class,
  Title                    = {A class of low-pass {FIR} input shaping filters achieving exact residual vibration cancelation},
  Author                   = {Cole, Matthew OT},
  Journal                  = {Automatica},
  Year                     = {2012},
  Number                   = {9},
  Pages                    = {2377--2380},
  Volume                   = {48},

  Publisher                = {Elsevier}
}

@Article{singer1990preshaping,
  Title                    = {Preshaping command inputs to reduce system vibration},
  Author                   = {Singer, Neil C and Seering, Warren P},
  Journal                  = {Journal of dynamic systems, measurement, and control},
  Year                     = {1990},
  Number                   = {1},
  Pages                    = {76--82},
  Volume                   = {112},

  Publisher                = {American Society of Mechanical Engineers}
}

@Article{singhose2010command,
  Title                    = {Command generation for flexible systems by input shaping and command smoothing},
  Author                   = {Singhose, William and Eloundou, R and Lawrence, Jason},
  Journal                  = {Journal of guidance, control, and dynamics},
  Year                     = {2010},
  Number                   = {6},
  Pages                    = {1697--1707},
  Volume                   = {33}
}

@Article{singhose2009command,
  Title                    = {Command shaping for flexible systems: A review of the first 50 years},
  Author                   = {Singhose, William},
  Journal                  = {International Journal of Precision Engineering and Manufacturing},
  Year                     = {2009},
  Number                   = {4},
  Pages                    = {153--168},
  Volume                   = {10},

  Publisher                = {Springer}
}

@Article{singh1995robust,
  Title                    = {Robust time-delay control of multimode systems},
  Author                   = {Singh, Tarunraj and Vadali, SR},
  Journal                  = {Int. J. of Control},
  Year                     = {1995},
  Number                   = {6},
  Pages                    = {1319--1339},
  Volume                   = {62},
  Publisher                = {Taylor \& Francis}
}

@Article{lim1999input,
  Title                    = {Input shaping design for multi-input flexible systems},
  Author                   = {Lim, Sungyung and Stevens, Homer D and How, Jonathan P},
  Journal                  = {Journal of dynamic systems, measurement, and control},
  Year                     = {1999},
  Number                   = {3},
  Pages                    = {443--447},
  Volume                   = {121},

  Publisher                = {American Society of Mechanical Engineers}
}

@InProceedings{Broeck2008linear,
  Title                    = {A linear programming approach to design robust input shaping},
  Author                   = {Van den Broeck, Lieboud and Pipeleers, Goele and De Caigny, Jan and Demeulenaere, Bram and Swevers, Jan and De Schutter, Joris},
  Booktitle                = {Proc. 10th Int. Workshop on Advanced Motion Control},
  Year                     = {2008},
  Pages                    = {80--85}
}

@Article{cole2011optimal,
  Title                    = {Optimal {FIR} input shaper designs for motion control with zero residual vibration},
  Author                   = {Cole, Matthew OT and Wongratanaphisan, Theeraphong},
  Journal                  = {Journal of Dynamic Systems, Measurement, and Control},
  Year                     = {2011},
  Number                   = {2},
  Pages                    = {021008},
  Volume                   = {133},

  Publisher                = {American Society of Mechanical Engineers}
}

@Article{cole2011discrete,
  Title                    = {A discrete-time approach to impulse-based adaptive input shaping for motion control without residual vibration},
  Author                   = {Cole, Matthew OT},
  Journal                  = {Automatica},
  Year                     = {2011},
  Number                   = {11},
  Pages                    = {2504--2510},
  Volume                   = {47},

  Publisher                = {Elsevier}
}

@Article{cole2013direct,
  Title                    = {A direct method of adaptive {FIR} input shaping for motion control with zero residual vibration},
  Author                   = {Cole, Matthew OT and Wongratanaphisan, Theeraphong},
  Journal                  = {IEEE/ASME Transactions on Mechatronics},
  Year                     = {2013},
  Number                   = {1},
  Pages                    = {316--327},
  Volume                   = {18},

  Publisher                = {IEEE}
}

@article{cole2018time,
  title={Time-domain prefilter design for enhanced tracking and vibration suppression in machine motion control},
  author={Cole, Matthew OT and Shinonawanik, Praween and Wongratanaphisan, Theeraphong},
  journal={Mech. Systems and Signal Proc.},
  volume={104},
  pages={106--119},
  year={2018},
  publisher={Elsevier}
}

@article{vyhlidal2015parameterization,
  title={Parameterization of input shapers with delays of various distribution},
  author={Vyhl{\'\i}dal, Tom{\'a}{\v{s}} and Hrom{\v{c}}{\'\i}k, Martin},
  journal={Automatica},
  volume={59},
  pages={256--263},
  year={2015},
  publisher={Elsevier}
}

@Article{pilbauer2015distributed,
  Title                    = {Distributed delay input shaper design by optimizing smooth kernel functions},
  Author                   = {Pilbauer, Dan and Michiels, Wim and Vyhl{\'\i}dal, Tom{\'a}{\v{s}}},
  Journal                  = {Journal of the Franklin Institute},
  Year                     = {2017},
  Number                   = {13},
  Pages                    = {5463--5485},
  Volume                   = {354},

  Publisher                = {Elsevier}
}

@article{Lau2002,
  author  = {Lau, Mark A. and Pao, Lucy Y.},
  title   = {Characteristics of Time-Optimal Commands for Flexible Structures with Limited Fuel Usage},
  journal = {Journal of Guidance, Control, and Dynamics},
  volume  = {25},
  number  = {2},
  pages   = {222--231},
  year    = {2002},
  doi     = {10.2514/2.4902}
}

@article{Majeed2025,
  author  = {Majeed, Majed A. and Alali, Mariam and Alghanim, Khalid and Alfadhli, Abdulaziz},
  title   = {Integrated time-optimal rigid-body and zero-vibration shapers on a two degrees of freedom overhead crane system},
  journal = {Journal of Vibration and Control},
  volume  = {31},
  number  = {11-12},
  pages   = {2340--2350},
  year    = {2025},
  doi     = {10.1177/10775463241257743}
}

@article{Maeda2026,
  author  = {Maeda, Minetaka and Matsuyama, Yoshihiro and Muragishi, Yasushi and Uchiyama, Naoki},
  title   = {Time-optimal motion trajectory generation incorporating an input shaper for overhead cranes operated by industrial servo systems},
  journal = {Mechanical Systems and Signal Processing},
  volume  = {258},
  pages   = {114708},
  year    = {2026},
  doi     = {10.1016/j.ymssp.2026.114708}
}

@article{Lau2003,
  author  = {Lau, Mark A. and Pao, Lucy Y.},
  title   = {Input shaping and time-optimal control of flexible structures},
  journal = {Automatica},
  volume  = {39},
  number  = {5},
  pages   = {893--900},
  year    = {2003},
  doi     = {10.1016/S0005-1098(03)00024-4}
}

@InProceedings{robertson2001multi,
  Title                    = {Multi-level optimization techniques for designing digital input shapers},
  Author                   = {Robertson, Michael J and Singhose, William E},
  Booktitle                = {American Control Conference, 2001. Proceedings of the 2001},
  Year                     = {2001},
  Organization             = {IEEE},
  Pages                    = {269--274},
  Volume                   = {1}
}



\end{document}